\documentclass[11pt,a4paper]{article}

\usepackage[utf8]{inputenc}
\usepackage[T1]{fontenc}
\usepackage{lmodern}
\usepackage{amsmath,amssymb,amsthm}
\usepackage{mathtools}
\usepackage{geometry}
\usepackage{hyperref}

\title{Relativistic Velocity Addition, Symmetric Polynomials,\\
and a Probabilistic Interpretation}
\author{%
  József Bíró \\
  Department of Telecommunications and Artificial Intelligence \\
  Faculty of Electrical Engineering and Informatics \\
  Budapest University of Technology and Economics \\
  {\tt email: biro@tmit.bme.hu}
}
\date{}

\theoremstyle{plain}
\newtheorem{theorem}{Theorem}[section]
\newtheorem{proposition}[theorem]{Proposition}

\theoremstyle{remark}

\begin{document}
\maketitle

\begin{abstract}
In one-dimensional special relativity the composition of velocities
is given by the Einstein addition law
\(
u \oplus v = (u+v)/(1+uv)
\)
(in units where the speed of light is $c=1$).
It is well known that this operation becomes ordinary addition
in terms of rapidities, $v=\tanh\phi$.
In this short note we observe that the $n$-fold composition
of collinear velocities admits a particularly transparent formulation
in terms of elementary symmetric polynomials:
the resulting velocity is the ratio of the sum of all
odd-degree symmetric products of the individual velocities
to the sum of all even-degree symmetric products.
Equivalently, it is the ratio of the odd and even parts of
the generating polynomial $P(z)=\prod_{i=1}^n (1+v_i z)$ evaluated at $z=1$,
or $(P(1)-P(-1))/(P(1)+P(-1))$.
We then give a generating-function interpretation
in terms of weighted subsets of $\{1,\dots,n\}$,
and a probabilistic interpretation in which the composite velocity
appears as the magnetization of a single Ising spin under
a multiplicatively tilted measure.
We also show how this framework provides a purely algebraic proof
of the bound $|v_{\mathrm{tot}}|<1$ without recourse to hyperbolic functions,
and briefly comment on connections to rapidities and hyperbolic geometry.
\end{abstract}

\section{Introduction}

In one-dimensional special relativity, collinear velocities do not add linearly.
In units where the speed of light is $c=1$, the velocity of a particle with velocity $u$
in an inertial frame that itself moves with velocity $v$ is given by the Einstein
velocity addition law
\begin{equation}\label{eq:einstein-add-intro}
  u \oplus v = \frac{u+v}{1+uv}.
\end{equation}
This operation is associative and commutative in one dimension, so for
$v_1,\dots,v_n\in(-1,1)$ the $n$-fold composition
\(
v_{\mathrm{tot}} := v_1\oplus v_2 \oplus \cdots \oplus v_n
\)
is unambiguously defined (independently of bracketing).
A classical parametrization of collinear boosts uses the \emph{rapidity} $\phi\in\mathbb{R}$,
defined by
\begin{equation}\label{eq:rapidity-def-intro}
  v = \tanh\phi
  \qquad\text{equivalently}\qquad
  \phi=\operatorname{artanh}(v)=\frac12\log\frac{1+v}{1-v}.
\end{equation}
In rapidity coordinates the composition of boosts becomes ordinary addition:
if $v_i=\tanh\phi_i$, then
\begin{equation}\label{eq:rapidity-add-intro}
  v_{\mathrm{tot}}
  = \tanh\!\Bigl(\sum_{i=1}^n \phi_i\Bigr)
  = \tanh\!\Bigl(\sum_{i=1}^n \operatorname{artanh}(v_i)\Bigr).
\end{equation}

The symmetric-polynomial formula for this composition is known; an explicit
product-based derivation is given by Cook~\cite{Cook2023}.
Our purpose is to present a unified exposition of its algebraic,
combinatorial, and probabilistic interpretations, rather than to claim
a new velocity-addition identity.
The generating polynomial $P(z)=\prod_i(1+v_i z)$ separates the composition
into odd- and even-degree symmetric sums and gives a weighted-subset
interpretation. Its values at $z=\pm1$ also yield a purely algebraic
proof of the speed bound.

The same polynomial defines a positive weight on a single Ising spin.
Under the resulting tilted measure the composite velocity is the mean spin,
while the total rapidity is the additive dimensionless field and half
the log-odds. Introducing an auxiliary field connects the even and odd
symmetric sums to a partition function and its derivative, and relates
velocity sensitivity to spin variance.

Section~\ref{sec:sympoly} derives the symmetric-polynomial identity.
Section~\ref{sec:comb} gives the weighted-subset interpretation and bounds.
Section~\ref{sec:prob} develops the spin model, its field derivatives,
and the log-odds interpretation. Section~\ref{sec:discussion} discusses
connections and possible extensions.

\section{Einstein addition and symmetric polynomials} \label{sec:sympoly}

Throughout we restrict attention to collinear velocities
$v_1,\dots,v_n \in (-1,1)$ with $c=1$.
We denote the $n$-fold Einstein composition by
\[
  v_{\mathrm{tot}} := v_1 \oplus v_2 \oplus \cdots \oplus v_n,
\]
where the operation $\oplus$ is associative in 1D,
so the order of bracketing is immaterial.

\subsection{Rapidity and exponential parametrization}

For each $v \in (-1,1)$ we may write $v = \tanh\phi$,
with $\phi \in \mathbb{R}$ the rapidity.
The hyperbolic tangent admits the representation
\[
  \tanh \phi = \frac{e^{2\phi} - 1}{e^{2\phi} + 1}.
\]
If $v_i = \tanh\phi_i$ and $\phi_{\mathrm{tot}} = \sum_{i=1}^n \phi_i$,
then $v_{\mathrm{tot}} = \tanh\phi_{\mathrm{tot}}$ and
\[
  e^{2\phi_{\mathrm{tot}}} = \prod_{i=1}^n e^{2\phi_i}.
\]
For a single velocity we have
\[
  e^{2\phi_i}
  = \frac{1+v_i}{1-v_i},
\]
so
\begin{equation}\label{eq:A-over-B}
  e^{2\phi_{\mathrm{tot}}}
  = \prod_{i=1}^n \frac{1+v_i}{1-v_i}
  = \frac{\prod_{i=1}^n (1+v_i)}{\prod_{i=1}^n (1-v_i)}.
\end{equation}
Let us therefore introduce the notation
\begin{equation}\label{eq:A-B-def}
  A := \prod_{i=1}^n (1 + v_i), \qquad
  B := \prod_{i=1}^n (1 - v_i),
\end{equation}
so that $e^{2\phi_{\mathrm{tot}}} = A/B$.

Using the expression
\[
  \tanh \phi
  = \frac{e^{2\phi}-1}{e^{2\phi}+1},
\]
we obtain
\begin{equation}\label{eq:vtot-A-B}
  v_{\mathrm{tot}}
  = \tanh\phi_{\mathrm{tot}}
  = \frac{\tfrac{A}{B} - 1}{\tfrac{A}{B} + 1}
  = \frac{A - B}{A + B}.
\end{equation}
Thus the total velocity is expressed simply in terms of $A$ and $B$,
which are polynomials in the velocities $v_i$.

\subsection{Elementary symmetric polynomials and parity}

We now expand $A$ and $B$ using elementary symmetric polynomials.
Write
\[
  A = \prod_{i=1}^n (1 + v_i)
    = \sum_{k=0}^n S_k,
\]
where $S_k$ is the sum of all $k$-fold products of distinct $v_i$:
\[
  S_k
  = \sum_{1 \le i_1 < \cdots < i_k \le n}
      v_{i_1} \cdots v_{i_k},
  \qquad k=0,\dots,n,
\]
with the convention $S_0 = 1$.
Similarly,
\[
  B = \prod_{i=1}^n (1 - v_i)
    = \sum_{k=0}^n (-1)^k S_k.
\]

We may then write
\begin{align*}
  A + B &= 2\,(S_0 + S_2 + S_4 + \cdots), \\
  A - B &= 2\,(S_1 + S_3 + S_5 + \cdots).
\end{align*}
Let us define the ``even'' and ``odd'' parts
\[
  S_{\mathrm{even}} := S_0 + S_2 + S_4 + \cdots, \qquad
  S_{\mathrm{odd}}  := S_1 + S_3 + S_5 + \cdots.
\]
Then
\[
  A + B = 2 S_{\mathrm{even}}, \qquad
  A - B = 2 S_{\mathrm{odd}},
\]
and~\eqref{eq:vtot-A-B} becomes
\begin{equation}\label{eq:vtot-Sodd-Seven}
  v_{\mathrm{tot}}
  = \frac{S_{\mathrm{odd}}}{S_{\mathrm{even}}}.
\end{equation}
This known identity~\cite{Cook2023} can be summarized as follows:
\begin{quote}
\emph{The composite velocity is the ratio of the sum
of all odd-degree symmetric products of the velocities
to the sum of all even-degree symmetric products.}
\end{quote}

Equivalently, one may think in terms of the polynomial
\[
  P(z) := \prod_{i=1}^n (1 + v_i z)
        = \sum_{k=0}^n S_k \, z^k.
\]
Then
\[
  P(1) = A, \qquad P(-1) = B,
\]
and
\[
  P(1) + P(-1) = 2 S_{\mathrm{even}}, \qquad
  P(1) - P(-1) = 2 S_{\mathrm{odd}}.
\]
Thus
\begin{equation}\label{eq:vtot-P}
  v_{\mathrm{tot}}
  = \frac{P(1) - P(-1)}{P(1) + P(-1)},
\end{equation}
or, in words,
\emph{the relativistic sum is the ratio of the odd and even parts
of the generating polynomial $P(z)$ at $z=1$.}

\section{Combinatorial interpretation and bounds} \label{sec:comb}

\subsection{Weighted subsets and parity}

The expansion of $P(z)$ has a straightforward combinatorial meaning.
Each term $S_k$ is a sum over all $k$-element subsets $S \subseteq \{1,\dots,n\}$,
and we may regard each subset $S$ as carrying a weight
\[
  w(S) := \prod_{i\in S} v_i.
\]
These are possibly signed weights when some velocities are negative;
they are not, in general, probabilities. The empty subset has weight $1$.
Then
\[
  S_k = \sum_{\substack{S \subseteq \{1,\dots,n\}\\ |S|=k}} w(S).
\]
Consequently
\begin{align*}
  S_{\mathrm{even}}
  &= \sum_{\substack{S \subseteq \{1,\dots,n\}\\ |S| \text{ even}}} w(S), \\
  S_{\mathrm{odd}}
  &= \sum_{\substack{S \subseteq \{1,\dots,n\}\\ |S| \text{ odd}}} w(S).
\end{align*}
The formula~\eqref{eq:vtot-Sodd-Seven} is thus equivalent to
\begin{equation}\label{eq:vtot-subsets}
  v_{\mathrm{tot}}
  = \frac{\displaystyle \sum_{|S|\ \mathrm{odd}} w(S)}
         {\displaystyle \sum_{|S|\ \mathrm{even}} w(S)}.
\end{equation}
In words:
\begin{quote}
\emph{The composite velocity is the ratio of the total weight
of all odd-cardinality subsets of $\{1,\dots,n\}$,
to the total weight of all even-cardinality subsets,
where the weight of a subset is the product of the velocities
indexed by that subset.}
\end{quote}

\subsection{Bounds from the product representation}

The representation~\eqref{eq:vtot-A-B} gives an immediate and purely
algebraic proof of the fact that the composite velocity lies in $(-1,1)$.

\begin{proposition}\label{prop:bound-general}
Let $v_1,\dots,v_n \in (-1,1)$ and $v_{\mathrm{tot}}$ be defined by
\eqref{eq:vtot-A-B} (equivalently, by $n$-fold Einstein addition).
Then
\[
  |v_{\mathrm{tot}}| < 1.
\]
\end{proposition}

\begin{proof}
For each $i$ we have $-1 < v_i < 1$, hence $1+v_i>0$ and $1-v_i>0$.
It follows that both $A$ and $B$ defined in~\eqref{eq:A-B-def} are strictly positive:
$A>0$, $B>0$.
Then $A+B>0$ and
\[
  |A-B| < A+B,
\]
since for strictly positive numbers one always has
$|A-B|<A+B$.
Dividing both sides by the positive quantity $A+B$ gives
\[
  \left|\frac{A-B}{A+B}\right| < 1,
\]
which is exactly $|v_{\mathrm{tot}}|<1$ by~\eqref{eq:vtot-A-B}.
\end{proof}

If one further assumes that all velocities are nonnegative,
then $v_{\mathrm{tot}}$ is automatically nonnegative.

\begin{proposition}\label{prop:bound-positive}
Assume $v_1,\dots,v_n \in [0,1)$.
Then $v_{\mathrm{tot}}$ defined by~\eqref{eq:vtot-A-B} satisfies
\[
  0 \le v_{\mathrm{tot}} < 1.
\]
Moreover, $v_{\mathrm{tot}}=0$ if and only if all $v_i$ vanish.
\end{proposition}

\begin{proof}
If $0 \le v_i < 1$, then $1+v_i \ge 1-v_i > 0$ for all $i$,
and for every $i$ with $v_i>0$ the inequality is strict.
Thus
\[
  A = \prod_i (1+v_i) \ge \prod_i (1-v_i) = B > 0,
\]
with $A>B$ unless $v_i=0$ for all $i$.
Therefore $A-B \ge 0$ and we conclude from~\eqref{eq:vtot-A-B} that
$v_{\mathrm{tot}} \ge 0$. The strict bound $|v_{\mathrm{tot}}|<1$
follows from Proposition~\ref{prop:bound-general}.
Finally, $v_{\mathrm{tot}}=0$ if and only if $A-B=0$,
which in the nonnegative case occurs if and only if $v_i=0$ for all $i$.
\end{proof}

In terms of the symmetric sums, note that
\[
  S_{\mathrm{even}} - S_{\mathrm{odd}}
  = \frac{A+B}{2} - \frac{A-B}{2} = B > 0,
\]
so in the case $v_i\ge 0$ we have the inequalities
\[
  S_{\mathrm{even}} > S_{\mathrm{odd}} \ge 0.
\]
This immediately implies $0 \le S_{\mathrm{odd}}/S_{\mathrm{even}} < 1$,
consistent with~\eqref{eq:vtot-Sodd-Seven}.

\section{Probabilistic interpretation}\label{sec:prob}

\subsection{A tilted spin and its effective field}

Let $\xi$ be a Rademacher spin with
$\mathbb{P}(\xi=+1)=\mathbb{P}(\xi=-1)=1/2$, and define
\begin{equation}\label{eq:W-def}
  W(\xi)=\prod_{i=1}^n(1+\xi v_i)=P(\xi).
\end{equation}
Every factor is strictly positive for $|v_i|<1$, so $W(\pm1)>0$.
Expanding in powers of $\xi$ and using its symmetric reference law gives
\begin{equation}\label{eq:parity-expectations}
  \mathbb{E}[W(\xi)]=S_{\mathrm{even}},\qquad
  \mathbb{E}[\xi W(\xi)]=S_{\mathrm{odd}}.
\end{equation}
Define the partition function relative to this reference law and the
associated tilted probability by
\begin{equation}\label{eq:partition}
  Z=\mathbb{E}[W(\xi)]=\frac{W(+1)+W(-1)}{2}>0,
  \qquad
  \mathbb{P}^*(\xi=s)=\frac{W(s)}{2Z},\quad s=\pm1.
\end{equation}
The factor $1/2$ is a reference-measure convention; the counting-measure
partition function is $2Z$, giving the same Gibbs probabilities.
Consequently,
\begin{equation}\label{eq:vtot-magnetization}
  \mathbb{E}^*[\xi]
  =\frac{\mathbb{E}[\xi W(\xi)]}{\mathbb{E}[W(\xi)]}
  =\frac{S_{\mathrm{odd}}}{S_{\mathrm{even}}}
  =v_{\mathrm{tot}}.
\end{equation}
Thus the composite velocity is the magnetization of a single Ising spin.
Each factor biases the same spin toward the sign of $v_i$; this is a
one-spin model with factorized weights, rather than an interacting
$n$-spin system.

Set
\begin{equation}\label{eq:field-add}
  h_i=\operatorname{artanh}(v_i),\qquad
  h=\sum_{i=1}^n h_i,\qquad
  C=\prod_{i=1}^n\sqrt{1-v_i^2}>0.
\end{equation}
The identity $1+s v_i=\sqrt{1-v_i^2}\,e^{s h_i}$ for $s=\pm1$
implies
\begin{equation}\label{eq:weight-field}
  W(s)=C e^{s h},\qquad
  \mathbb{P}^*(\xi=s)=\frac{e^{s h}}{2\cosh h}.
\end{equation}
Here $h$ is a dimensionless field (inverse temperature times physical
field energy in conventional Ising notation). In particular,
\begin{equation}\label{eq:parity-hyperbolic}
  S_{\mathrm{even}}=C\cosh h,\qquad
  S_{\mathrm{odd}}=C\sinh h,
\end{equation}
and
\begin{equation}\label{eq:tanh-field}
  v_{\mathrm{tot}}=\tanh h
  =\tanh\!\left(\sum_i\operatorname{artanh}(v_i)\right).
\end{equation}

\subsection{An auxiliary field, susceptibility, and sensitivity}

Introduce an auxiliary dimensionless field $t$, holding the velocities fixed:
\begin{equation}\label{eq:partition-probe}
  Z(t)=\frac12\sum_{s=\pm1}e^{ts}W(s)
      =\frac{e^tP(1)+e^{-t}P(-1)}{2}
      =C\cosh(h+t).
\end{equation}
Then
\begin{equation}\label{eq:partition-parity}
  Z(0)=S_{\mathrm{even}},\qquad Z'(0)=S_{\mathrm{odd}}.
\end{equation}
The even sum is therefore the partition function at zero probe field,
whereas the odd sum is its field derivative, or spin-weighted sum.
The latter can be negative and is not a positive partition-function contribution.
The first two logarithmic derivatives are
\begin{align}
  \left.\frac{\partial\log Z(t)}{\partial t}\right|_{t=0}
    &=v_{\mathrm{tot}},\label{eq:logZ-mean}\\
  \left.\frac{\partial^2\log Z(t)}{\partial t^2}\right|_{t=0}
    &=\operatorname{Var}^*(\xi)=1-v_{\mathrm{tot}}^2.
    \label{eq:logZ-variance}
\end{align}
The second identity is also the dimensionless susceptibility
$\partial\tanh(h)/\partial h$. Differentiating with respect to an
individual velocity gives
\begin{equation}\label{eq:sensitivity}
  \frac{\partial v_{\mathrm{tot}}}{\partial v_j}
    =\frac{1-v_{\mathrm{tot}}^2}{1-v_j^2}>0.
\end{equation}
This factorization separates a global distance-to-saturation term from
local amplification. It proves strict monotonicity in each $v_j$
throughout $(-1,1)^n$, including when all velocities vanish.
For nonnegative velocities the total field and magnetization are nonnegative,
consistent with Proposition~\ref{prop:bound-positive}.

\subsection{Log-odds, rapidities, and evidence accumulation}

For a spin $\sigma\in\{-1,+1\}$ with mean $v\in(-1,1)$,
$\mathbb{P}(\sigma=\pm1)=(1\pm v)/2$. Its log-odds satisfy
\begin{equation}\label{eq:log-odds}
  \log\frac{\mathbb{P}(\sigma=+1)}{\mathbb{P}(\sigma=-1)}
    =\log\frac{1+v}{1-v}=2\operatorname{artanh}(v).
\end{equation}
Thus rapidity is half the log-odds. Multiplication of the factors in
$W$ multiplies the odds:
\begin{equation}\label{eq:field}
  \frac{\mathbb{P}^*(\xi=+1)}{\mathbb{P}^*(\xi=-1)}
    =\prod_i\frac{1+v_i}{1-v_i}=e^{2h}.
\end{equation}
This is the algebra of multiplicative likelihood-ratio contributions.
For a Bayesian interpretation with conditionally independent observations
$E_i$ given a binary hypothesis $H$, choose likelihood ratios
$\mathbb{P}(E_i\mid H=+1)/\mathbb{P}(E_i\mid H=-1)
=(1+v_i)/(1-v_i)$. With equal prior odds, the posterior mean of $H$
is then $v_{\mathrm{tot}}$. Conditional independence justifies that
statistical factorization; it is not needed to define the algebraic
weight $W$ itself.

\subsection{Connection with tanh activation}

A tanh neuron computes $y=\tanh(b+\sum_i w_i x_i)$.
Writing $a_i=w_i x_i$ and $v_i=\tanh a_i$ gives the exact identity
\[
  y=(\tanh b)\oplus v_1\oplus\cdots\oplus v_n.
\]
The additive neuron inputs correspond to rapidities, rather than to the
bounded velocities themselves. The same functional form appears in
single-site conditional means of Ising models and in mean-field equations
for Hopfield-type networks. This is a shared mathematical structure;
it does not by itself identify neural dynamics with relativistic motion.
A gain parameter $\beta$ produces $\tanh(\beta h)$, tending to
$\operatorname{sign}(h)$ as $\beta\to\infty$ for $h\ne0$, while
remaining zero at $h=0$.

\section{Discussion and outlook}\label{sec:discussion}

The rapidity parametrization and the identity
$v_{\mathrm{tot}}=\tanh\!\big(\sum_i \operatorname{artanh}(v_i)\big)$
are classical in one-dimensional special relativity; see, e.g.,
Mermin's axiomatic treatment~\cite{Mermin1984}.
In higher dimensions, Einstein velocity addition is naturally framed
in the theory of gyrogroups and gyrovector spaces, which connects the
algebraic structure of relativistic composition to hyperbolic geometry;
see Ungar~\cite{Ungar2009}.

We have revisited the known symmetric-polynomial identity~\cite{Cook2023}
and shown how the $n$-fold Einstein composition
of collinear velocities admits a compact description in terms
of elementary symmetric polynomials: the resulting velocity
is given by~\eqref{eq:vtot-Sodd-Seven}, i.e.\ as the ratio
of the odd- and even-degree symmetric sums in the velocities
or, equivalently, by~\eqref{eq:vtot-P} in terms of the values
of the generating polynomial $P(z)=\prod_i(1+v_i z)$ at $z=\pm1$.
This provides a simple combinatorial picture in terms of weighted subsets
with parity and yields a purely algebraic proof of the bound
$|v_{\mathrm{tot}}|<1$.

We have also given a probabilistic interpretation in which
$v_{\mathrm{tot}}$ appears as the magnetization of a single
Ising spin under a multiplicatively tilted measure,
and identified rapidity as half the log-odds and as a dimensionless field.
The auxiliary-field partition function makes the even sum and the odd sum
its value and first derivative, respectively, and identifies susceptibility
with spin variance.
This connects the algebra of relativistic velocity addition
to standard constructions in probability theory and statistical mechanics.

Beyond the one-dimensional setting considered here,
relativistic velocity addition generalizes to a noncommutative,
nonassociative operation on the open velocity ball in $\mathbb{R}^3$
(Einstein velocity addition),
which has been fruitfully studied in the framework of gyrogroups and
gyrovector spaces; it would be interesting to investigate whether
analogues of the parity-splitting and one-spin partition-function
pictures persist in higher-dimensional or geometric settings.

\end{document}